# Differential Effects of Seed Priming and Foliar Application of Plasma-Activated Water on Growth of Bush Bean in Pot Trials.

Mustafa Ghulam[1], Ramin Mehrabifard[2], Farshid Ghaderi-Far[3], Marianna Molnárová[1], Zdenko Machala[2], Božena Šerá[1]*

[1] Department of Environmental Ecology and Landscape Management, Comenius University Bratislava, Ilkovičova 6, 842 15 Bratislava, Slovakia

[2] Division of Environmental Physics, Faculty of Mathematics, Physics and Informatics, Comenius University Bratislava, Mlynská dolina, 842 48 Bratislava, Slovakia

[3] Department of Agronomy, Gorgan University of Agricultural Sciences and Natural Resources, Gorgan, Iran

*Corresponding author

Email address: bozena.sera@uniba.sk (Božena Šerá)

## Abstract

Plasma-activated water (PAW) delivers reactive oxygen and nitrogen species (RONS) to plants via seed priming or foliar spraying, but their relative effectiveness under outdoor conditions is not well understood. Here, we compared PAW seed priming, repeated PAW foliar spraying, and their combination using a determinate bush-type common bean (*Phaseolus vulgaris* L.) grown in outdoor pots. PAW was generated by transient spark discharge (1 kHz, 1 mL water per needle per minute). Seed PAW priming primarily accelerated emergence and improved stand establishment, whereas repeated foliar PAW spraying produced the strongest effects on vegetative growth, increasing plant height (~54%), fresh biomass (~60%), dry biomass (~52%), and daily growth rate. Priming alone selectively increased chlorophyll *b*, while chlorophyll *a* and total carotenoids remained unchanged. Protein thiols and total proteins were unaffected across treatments, indicating no detectable changes in these measured biochemical parameters. The combined treatment showed no clear advantage over foliar spraying alone. Overall, the responses to PAW differed according to application mode, with seed priming primarily affecting early establishment and foliar application producing stronger effects on vegetative growth under the conditions tested. Further studies across additional cultivars, growth habits, and field environments are warranted to assess the consistency and agronomic relevance of these responses.

# Introduction

Common bean (*Phaseolus vulgaris* L.) is one of the world's most important food legumes and is widely cultivated for direct human consumption (Leitão et al. 2017; Mbiu et al. 2025). It is particularly important in Latin America and many parts of Africa, where it contributes substantially to food and nutritional security (Hesami and Yoosefzadeh-Najafabadi 2025; Matumba et al. 2025). Common bean is a relatively inexpensive source of dietary protein and is also rich in dietary fibre, vitamins, and minerals, supporting its importance in diets across many developing regions. (Leitão et al. 2017; Mwense et al. 2024). Among cultivated forms, the determinate bush type (Type I growth habit) occupies a central position in mechanized agriculture (Kelly 2001). Bush beans produce a compact, self-supporting canopy that terminates in an apical inflorescence after approximately five trifoliolate nodes, enabling synchronous pod set and compatibility with combined harvesting (Kelly 2001; Kim et al. 2022; Wanjohi et al. 2023). Their compressed vegetative phase, typically 45 to 65 days, makes them suited to intensive rotations and short growing windows at higher latitudes. Any pre-sowing or in-season treatment intended for bush beans must therefore operate within this narrow developmental corridor (Beebe et al. 2013; Gomes et al. 2020).

PAW has attracted attention as an environmentally benign crop bio-stimulant. PAW produced by exposing water to cold atmospheric plasma (CAP), contains a suite of reactive oxygen and nitrogen species (RONS), principally $H_2O_2$, $O_3$, $NO_2^-$, and $NO_3^-$, that can modulate plant growth through both redox signalling and supplementary nitrogen provision (Zambon et al. 2020; Kizer et al. 2025; Cai and Sera 2026; Ghulam et al. 2026). The biological effects of PAW are generally attributed to RONS and, depending on the preparation conditions, to nitrogen-containing ions and other physicochemical properties. These components may influence redox signalling, antioxidant responses, nutrient metabolism, and hormonal regulation (Zambon et al. 2020; Evran et al. 2024). However, the relative contribution of individual PAW components is highly dependent on the plasma source, treatment conditions, water composition, storage time, application route, plant species, and applied dose (Chou and Ting 2023; Puač and Škoro 2025). Recent mechanistic studies have shown that individual reactive species can have contrasting effects on plant responses, further indicating that PAW should not be considered a uniform treatment with a single biological mode of action (Judée et al. 2018; Mai-Prochnow et al. 2021; Wang et al. 2023). These species can soften seed coats, modulate hormonal balance during imbibition, supply bioavailable nitrogen, and activate antioxidant defence pathways in seedlings (Chakraborti et al. 2022; Adeboye et al. 2025; Yang et al. 2025).

The literature indicates two principal PAW application routes: seed priming, where seeds are soaked before sowing, and foliar spraying, which is applied repeatedly to the canopy during vegetative growth. Seed priming and foliar application provide PAW to different plant tissues and developmental stages and may therefore produce different physiological responses. During seed priming, seeds are exposed to PAW during imbibition, allowing reactive species and other soluble components to interact with the seed surface and developing embryo before or during germination (Rashid et al. 2021a; Kushwaha et al. 2026). Consequently, seed priming is particularly relevant to germination rate, emergence and early seedling establishment. In contrast, foliar application delivers PAW directly to established leaves during vegetative development and may therefore influence processes associated with leaf function and biomass accumulation (Mosha et al. 2025; Okruhlicová et al. 2025). These differences provide a physiological basis for comparing the two application routes rather than assuming that they produce equivalent effects. These methods can be used individually or in combination, with studies suggesting that their complementary effects may be strategically combined for enhanced results (Thirumdas et al. 2018; Veerana et al. 2024; Ahmed et al. 2025). Both routes have shown positive effects on germination, biomass, and antioxidant enzyme activity in wheat, barley, maize, pea, lettuce, and rice (Gierczik et al. 2020; Kostoláni et al. 2021; Ndiffo Yemeli et al. 2021; Rashid et al. 2021b; Asghari et al. 2025; Mehrabifard et al. 2025).

Generally, studies involving PAW as a bio-stimulant in legumes rarely compare different genotypes or growth types within the same species. Most investigations rely on a single cultivar and then generalise their findings to the entire species (Šerá et al. 2021; Anu et al. 2025). As a result, whether a PAW formulation that works well for one growth habit is equally effective for another remains poorly explored. This question has practical implications: determinate bush beans are the backbone of mechanised agriculture in temperate regions, whereas indeterminate climbing beans are the mainstay of traditional, staked smallholder systems in tropical highlands; all of which could modulate how and when RONS signals translate into growth responses (Mmbaga et al. 2014; Sisodia et al. 2018; Considine and Foyer 2021; Sica et al. 2021; Beagley et al. 2025). Moreover, to our knowledge, the interaction between PAW application mode (seed priming vs foliar spraying) and plant architecture has not been thoroughly investigated. In determinate plants, the apical meristem converts to a floral bud after approximately five trifoliolate nodes, shortening the window during which priming-derived RONS can influence stem elongation (Clark and Francis 1985; van Buer et al. 2019). Conversely, the compact canopy of bush types may alter foliar interception and distribution of spray-applied PAW relative to the open, vertically trained canopy of climbers. Differences in plant growth habit and canopy architecture may influence how plants respond to different PAW application methods. For example, foliar application exposes leaves directly to PAW-derived reactive species, whereas seed priming acts before or during germination and early seedling establishment. However, whether plant architecture modifies the relative effectiveness of these application routes remains unclear and requires direct comparison among cultivars with contrasting growth habits.

Further building on our recent study (Ghulam et al. 2026), which examined a climbing bean variety, we are not aware of a prior PAW study specifically comparing application modes in a Type I determinate bush bean, based on our literature search. Although PAW has been investigated as a seed treatment, irrigation input, and foliar treatment, the relative effects of seed priming and foliar application have not been sufficiently resolved under comparable outdoor growing conditions to our knowledge. In particular, it remains unclear whether seed priming primarily influences establishment-related traits whereas foliar application produces stronger responses during subsequent vegetative growth and biomass accumulation. The response to combining both application routes is also uncertain, because successive PAW exposures may not necessarily produce additive effects. A direct comparison of seed priming, foliar application, and their combination within the same experiment can therefore help distinguish the developmental stages and growth traits most responsive to each application route. Therefore, the objectives of this study were: (1) to compare the effects of different PAW application modes on seedling emergence, vegetative growth, biomass, photosynthetic pigments, protein thiol groups, and total protein content in determinate bush bean under outdoor pot conditions; (2) to determine how PAW application mode influences growth and physiological responses in this growth habit; and (3) to discuss the potential practical implications of these responses for PAW application in bean production systems.

## Materials and Methods

### Multi-needle Transient Spark Discharge

A transient spark (TS) discharge is a temporary electrical discharge that occurs in a gas, e.g. ambient air, when at least one electrode is exposed to a transient strong electric field. This causes a strong ionization wave leading to ionization, excitation and dissociation of gas molecules and creates a narrow but intense plasma channel of high current. In contrast to a continuous arc, thanks to its special electrical circuit the discharge event lasts only a few tens of nanoseconds to microseconds and immediately extinguishes before a substantial heating takes place, preventing electrode damage and prolonged high current flow. These events are then repetitive with a typic frequency of a few kHz

A 4.7 MΩ ballast resistor and a 100 pF parallel capacitor are used to link each needle (stainless steel) independently to a DC power supply. The grounded electrode common for 21 parallel sparks is covered with a layer of treated water. The distance between the needle electrode tips and the water surface is approximately one centimetre. The vessel dimensions are 28 × 17.5 × 1 cm. The distance between nozzles in the same row is 4 cm, and the distance between adjacent rows is 3.5 cm. For water, the duration of plasma activation was set at 1 mL $min^{-1}$, which means that each millilitre of water was exposed to plasma activation for an average of one minute, the same for 10ml/10 min per electrode. To keep the same range for a larger amount of water, 21 electrodes treated 600 millilitres of water with TS plasma for 28.6 minutes. Figure 1 shows a schematic and a photo of the multi-needle transient spark discharge setup. The power supplied to the plasma is calculated from the electrical characteristics when measuring plasma power using voltage and frequency. At any given moment t, the instantaneous power, P(t), is determined by:

$$P(t) = V(t).I(t) \qquad (1)$$

Where V(t) is voltage, and I(t) is current. To find the average power over one cycle, we integrate P(t) over the period (T):

$$P_{avg} = \frac{1}{T}\int_0^T P(t)dt = \frac{1}{T}\int_0^T V(t).I(t)\,dt \qquad (2)$$

The average calculated power of the multi-needle TS is 43.7 W, or 2.08 W per needle for a frequency of 1 kHz. Details of the plasma reactor were explained in our previous works (Ghulam et al. 2026; Mišúthová et al. 2026).

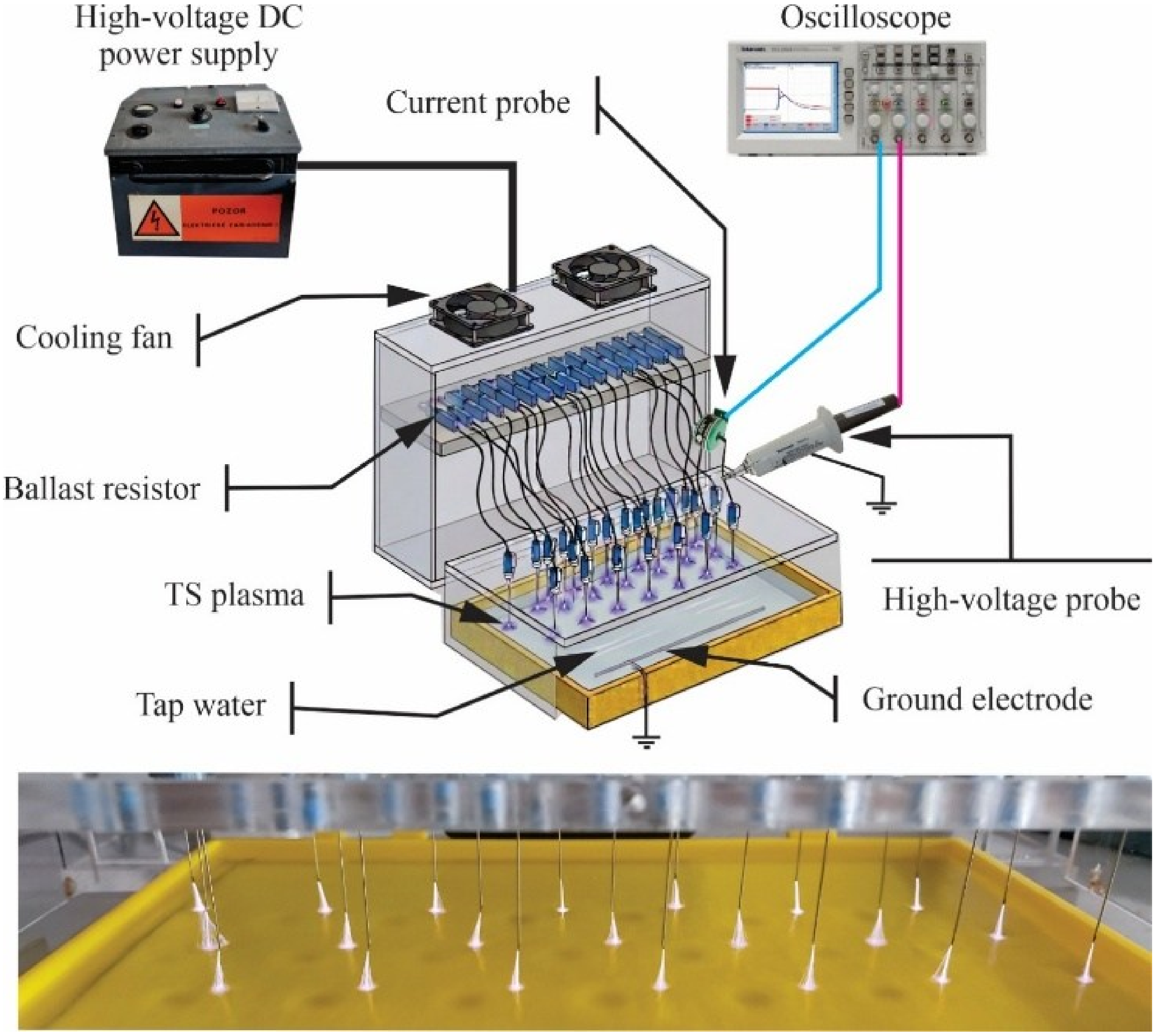

**Figure 1**. Schematic and photograph of the multi-needle transient spark discharge for water treatment.

## Physicochemical Parameters of PAW

Physicochemical parameter measurements of PAW were performed immediately after preparation. A portable meter (WTW ProfiLine 3310, Weilheim, Germany) was used to monitor the pH and oxidation-reduction potential (ORP). A digital conductivity meter (GMH 3430, GREISINGER electronic, Germany) is used to detect temperature and electrolytic conductivity (EC). The 4-in-1 Multi Meter (Noyafa Digital, Philippines) is used to test total dissolved solids (TDS).

The concentration of $H_2O_2$ in PAW was quantified by its reaction with titanyl ions derived from titanium oxysulfate ($TiOSO_4$), resulting in a yellow compound of pertitanic acid with a peak absorbance at 407 nm (Eisenberg 1943):

$$Ti^{4+} + H_2O_2 + 2H_2O \rightarrow TiO_2H_2O_2 + 4H^+ \qquad (3)$$

The Shimadzu 1900 UV-Vis spectrometer is used to measure the absorption spectra. The resulting yellow chemical remains stable for at least six hours. Before the samples containing $H_2O_2$ are mixed with the $TiOSO_4$ reagent, a 60-mM solution of sodium azide ($NaN_3$) is added to prevent the breakdown of $H_2O_2$ by the interaction with nitrites in PAW. Under acidic conditions, nitrites are rapidly converted to molecular nitrogen by sodium azide.

$$3N_3^- + NO_2^- + 4H^+ \rightarrow 5N_2 + 2H_2O \qquad (4)$$

After adding azide to the samples, we add the titanium oxysulfate reagent. The $TiOSO_4$ to the sample ratio is 2:1.

We used the indigo colorimetric technique using indigo blue reagent to detect the quantity of dissolved ozone in PAW (Bader and Hoigné 1981). This technique depends on the quick and accurate reaction of ozone with indigo blue dye in acidic conditions, which breaks down the molecular structure of the dye and causes it to bleach or fade. The peak absorbance of indigo blue at 600 nm is quantitatively reduced as a result of the bleaching process. The amount of ozone present in the sample is directly correlated with the degree of the absorbance decrease. Thus, the amount of dissolved ozone may be precisely calculated by measuring the change in absorbance with a UV-Vis spectrophotometer (Shimadzu 1900).

Nitrite ($NO_2^-$) was quantified using a commercial kit containing Griess reagent (Cayman Chemicals, Ann Arbour, MI, USA), resulting in a pink azo-product with a maximal absorbance peak at 540 nm (Moorcroft et al. 2001). The $NO_2^-$ concentration in PAW is proportional to this absorbance and is calculated from the calibration curve.

For nitrate ($NO_3^-$) measurement in PAW we used 2,6-dimethylphenol (DMP) (Sigma-Aldrich, USA), which, when reacted with nitrate in sulfuric and phosphoric acid solution, reacts to form 4-nitro-2,6-dimethylphenol that is spectrophotometrically detected at ~330 nm (Veronico et al. 2021). The $NO_3^-$ concentration in PAW is proportional to this absorbance and is calculated from the calibration curve. However, when PAW contains both $NO_2^-$ and $NO_3^-$, the DMP chemical probe is also sensitive to $NO_2^-$, hence precise measurement of $NO_2^-$ by the Griess reagent and its subtraction from the DMP absorbance was applied. Calibration curves were prepared using sodium nitrite and sodium nitrate standard solutions. Seven calibration points were used, yielding correlation coefficients ($R^2$) above 0.98. The calibration range for hydrogen peroxide was 0 to 3 mM, nitrite analysis was 0 to 1 mM, and for nitrate analysis was 0 to 2 mM.

## Plant Material

Seeds of a determinate bush bean (*Phaseolus vulgaris* L.) cultivar ‘Casablanka 10103’ were obtained from professional seed company (OSIVA MORAVIA, Czech Republic). This variety produces compact, self-supporting plants that terminate in an apical inflorescence after five to six trifoliolate nodes, typically reaching 40–65 cm at maturity. Only ripe, intact, surface-untreated (unpeeled), and visually uniform seeds were used. The weight of a thousand seeds was ~ 335 g.

## Experimental Design and Growth Conditions

The outdoor pot trial was conducted in summer 2025 at the Faculty of Natural Sciences, Comenius University Bratislava (48 08’57.6” N, 17 04’19.9” E). Four treatments were established: (i) control (tap water priming), (ii) priming (seeds primed with PAW), (iii) spraying (plants receiving foliar PAW application during vegetative growth), and (iv) priming+spraying (seed PAW priming combined with plant foliar PAW). Each treatment comprised three replicate pots, arranged in a completely randomized design (CRD); the pot was the experimental unit for all statistical analyses. Morphological, biomass, and biochemical values reported below represent pot-level means computed from all plants sampled per pot (n = 3 per treatment). Plastic pots (90 L) filled with commercial peat substrate (Substrat univerzalny zahradny, Nature Garden, Slovakia) were used. Three seeds were sown in each of nine holes per pot (3 x 9 arrangement, 3-4 cm depth), in total 27 seeds per pot (81 seeds per treatment). The pots were checked regularly throughout the experiment and irrigated every second day according to the moisture condition of the substrate. Tap water was used for irrigation and was applied uniformly using a 10-L watering can. Irrigation was performed to maintain adequate substrate moisture while avoiding excessive watering and waterlogging. No additional fertilization was applied during the experiment. Experimental design was used according to our preceding study, Ghulam et al. (2026), which is demonstrated in Figure 2.

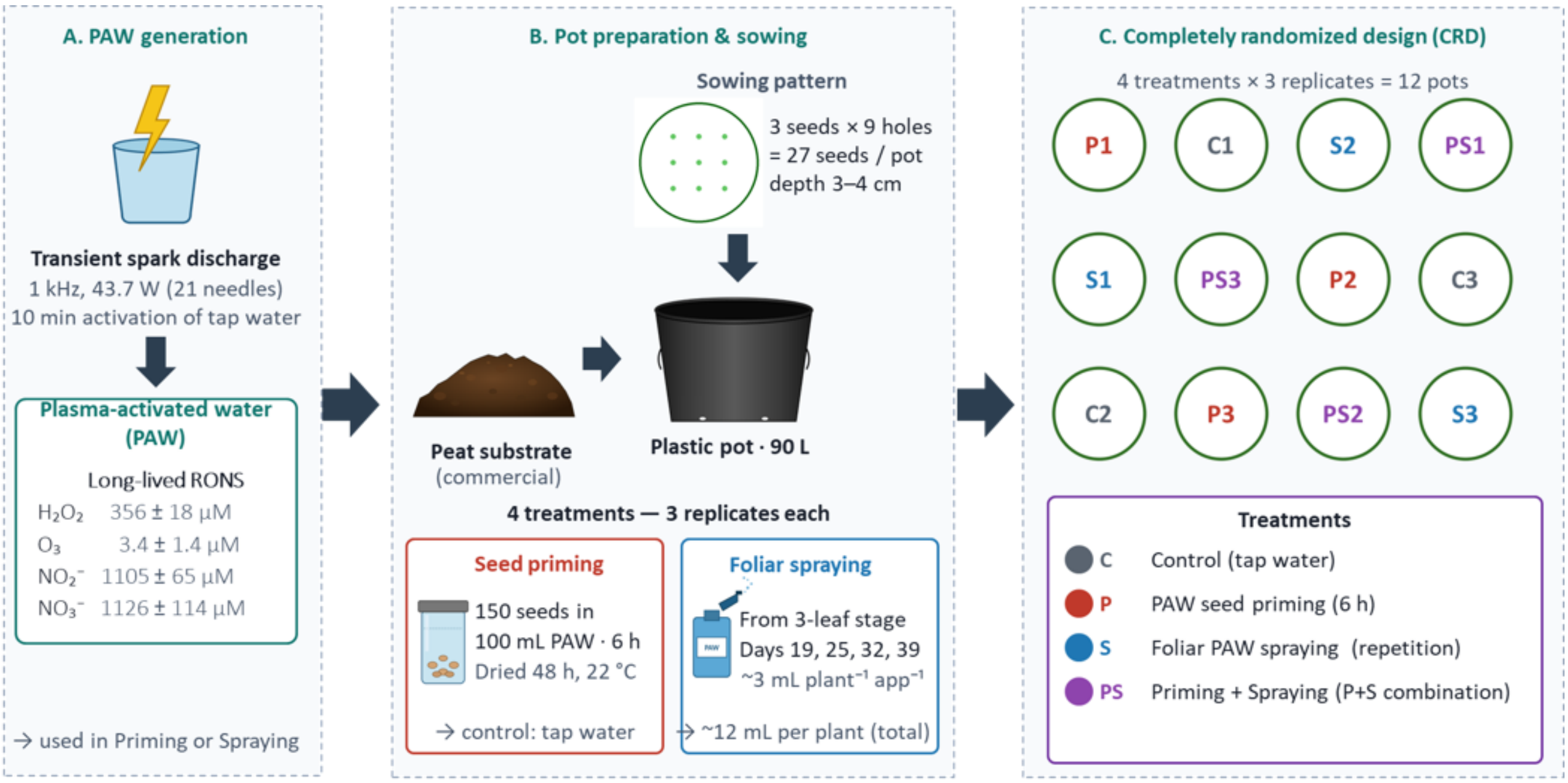

**Figure 2.** Experimental design where (A) PAW generation by transient spark discharge, producing long-lived RONS. (B) Pot experiment setup and PAW application as seed priming or foliar spraying. (C) Completely randomized design with four treatments: control (C), priming (P), spraying (S), and priming + spraying (PS), with three replicates.

## PAW applications

PAW was freshly prepared in the physics laboratory immediately before each application. After generation, PAW was transported to the experimental site, requiring approximately 5 min, and was used immediately for either seed priming or foliar application. For each foliar application event, fresh PAW was prepared and applied without prolonged storage. Seed priming was performed by immersing 150 seeds in 100 mL of freshly prepared PAW, corresponding to approximately 0.67 mL PAW per seed. The seeds were placed in glass flasks containing the PAW and covered with aluminium foil. The flasks were gently agitated for a few minutes at the beginning of the treatment to ensure adequate contact between the seeds and PAW and were then left undisturbed for the remainder of the 6 h priming period. After priming, the seeds were removed from the PAW and dried at room temperature (22 °C) for 48 h before sowing. The corresponding control seeds were subjected to the same procedure using tap water instead of PAW. Foliar spraying was initiated at the three-leaf stage and repeated on days 19, 25, 32, and 39 of plant cultivation. A high-pressure nozzle bottle ensured uniform coverage (~3 mL PAW per plant per application). Thus, each plant received a total of ~12 mL PAW over the four foliar applications. With ~27 plants per pot, ~81 mL of PAW was applied per pot during each spraying event, totalling ~324 mL per pot over the four applications. Foliar PAW applications were performed using a 200 mL manually operated hand-spray atomiser. Approximately 3 mL $plant^{-1}$ was applied directly to the foliage at each application (Škarpa et al. 2020; Rashid et al. 2021b). The same sprayer and application procedure were used for all foliar treatments. The application volume was standardised to provide uniform foliage wetting without visible runoff.

## Seedling Emergence

Seedling emergence was monitored daily for 11 days after sowing, as low temperature conditions delayed emergence. Seedling emergence was defined as the appearance of cotyledons above the soil surface. Cumulative seedling emergence was expressed as the progressive total percentage of emerged seedlings recorded each day relative to the total number of seeds sown.

## Plant Growth and Biomass Parameters

Shoot length (SL, cm) was measured daily from seedling emergence until harvest using a ruler with 1 mm precision, from the substrate surface to the apical tip, in order to monitor vegetative growth over time. Temporal shoot length data were subsequently fitted to simple linear regression models for each treatment, and the resulting slope coefficients were used as estimates of daily shoot growth rate. At harvest, plants were carefully removed from the pots, and roots were gently washed with tap water to remove adhering substrate particles. Plants were then separated into shoots (aboveground parts) and roots (belowground parts). Final shoot length (SL, cm) was recorded, while root length (RL, cm) was measured from the crown to the tip of the longest root. The root-to-shoot length ratio (RL/SL) was calculated, and plant length (PL, cm) was determined as the sum of root and shoot lengths (PL = RL + SL). Fresh weights of shoots and roots were measured separately using an analytical balance with 0.01 g sensitivity. Total plant fresh weight (PFW, g) was calculated as the sum of root fresh weight and shoot fresh weight. Plant material was then oven-dried at 50 °C for 48 h until constant weight was achieved. Root dry weight (RDW, g) and shoot dry weight (SDW, g) were determined separately, and total plant dry weight (PDW, g) was calculated as the sum of root and shoot dry weights (PDW = RDW + SDW).

## Sample Preparation and Biochemical Analyses

Young leaves were collected from the middle portion of all plants within each pot during the vegetative growth stage, exactly 7 weeks after sowing. Leaves from all plants within each pot were pooled to obtain one composite sample representing each pot. Thus, the three pots per treatment represented three independent biological replicates ($n = 3$ per treatment). The same leaf developmental stage and sampling procedure were applied to all treatments. The collected leaf samples were immediately frozen in liquid nitrogen, then spread on aluminium foil and air-dried in the shade. After drying, approximately 40 mg of dry mass (DM) of the pooled leaf material was homogenised in 6 mL of 95% ethanol to prepare a 0.67% (w/v) homogenate. Each biochemical determination was performed in triplicate as technical measurements from the corresponding biological sample. This extract was used for the spectrophotometric determination of photosynthetic pigments, total soluble proteins, and protein thiol (–SH) groups. All biochemical measurements were performed in triplicate.

Chlorophyll *a*, chlorophyll *b*, and total carotenoids were calculated from absorbance values at 665, 649, and 470 nm using the equations of Lichtenthaler and Wellburn (1983) as adapted by (Molnárová and Fargašová 2012):

$$\text{Chlorophyll } a \text{ (ug/mL)} = 13.95 \text{ x A665} - 6.88 \text{ x A649} \tag{6}$$

$$\text{Chlorophyll } b \text{ (ug/mL)} = 24.96 \text{ x A649} - 7.32 \text{ x A665} \tag{7}$$

$$\text{Total carotenoids (ug/mL)} = (1000 \text{ x A470} - 2.05 \text{ x Chl } a - 114.8 \text{ x Chl } b) / 245 \tag{8}$$

Pigment concentrations were then expressed per unit dry mass:

$$\text{ug pigment/mg DM} = ((\text{ug pigment / mL}) \text{ x } (6 \text{ mL ethanol}))/(40 \text{ mg DM}) \quad . \tag{9}$$

Total proteins were determined by the (Bradford 1976) with the following modification: 0.5 mL of the 0.67% (w/v) leaf homogenate (instead of 0.1 mL) was mixed with 1 mL of Coomassie Brilliant Blue G-250 reagent. The mixture was incubated for 10 minutes at room temperature (instead of 5 minutes). Absorbance was measured at 595 nm, where blank was 95% ethanol. Bovine serum albumin dissolved in distilled water served as the calibration standard. All other steps followed the original procedure (Bradford 1976).

Protein thiol groups (-SH) were determined using Ellman’s reagent (5,5’-dithiobis(2-nitrobenzoic acid), DTNB) following the method of (Viner et al. 1996), adapted (Molnárová and Fargašová 2012). An aliquot of 0.5 mL of the 0.67% (w/v) leaf homogenate in 95% ethanol was reacted with 0.1 mL of 20 mmol $dm^{-3}$ DTNB. The sample was briefly vortexed and incubated for 45 min at room temperature. Absorbance was measured at 412 nm against a 95% ethanol blank. The molar extinction coefficient of DTNB ($\varepsilon_{412} = 1.36 \times 10^4$ $M^{-1}$ $cm^{-1}$) was used for quantification. Results were expressed as nmol –SH $mg^{-1}$ DM.

## Data analysis

The GERMINATOR package was used to analyze emergence data (Joosen et al. 2010). Cumulative seedling emergence data were fitted using the four-parameter Hill function implemented in the GERMINATOR package (Joosen et al. 2010). The model was fitted by least-squares estimation to the cumulative emergence data for each experimental replicate. The fitted parameters describe the lower asymptote, maximum cumulative emergence, curve shape, and time required to reach 50% emergence ($T_{50}$). The fitted curves were used to obtain maximum emergence, $T_{50}$, and the area under the emergence curve (AUC). Parameter estimates were accompanied by 95% confidence intervals where supported by the fitted model. Treatment differences in derived emergence parameters were evaluated using one-way ANOVA followed by Tukey's HSD test at $\alpha = 0.05$.

## Results

Figure 3 shows the electrical characteristics of the multi-needle transient spark (TS) discharge used for water treatment. In the single-pulse waveform, the voltage increased to approximately 8–9 kV before breakdown, followed by a transient current pulse and a rapid decrease in voltage. The subsequent decay of the voltage and current indicates termination of the individual discharge event. The repeated waveform in Figure 3B shows the periodic operation of the TS discharge at 1 kHz. The subsequent decaying voltage and current indicate discharge quenching as the energy stored in the circuit is dissipated into the plasma and surrounding liquid. Figure 3 (B) presents the applied voltage waveform over several milliseconds, demonstrating repetitive TS operation characterized by periodic voltage build-up and abrupt collapse corresponding to successive discharge events. This repetitive pulsed behaviour ensures continuous generation of energetic electrons and reactive species while maintaining a non-thermal plasma regime, which is essential for effective plasma–liquid interactions and the production of reactive oxygen and nitrogen species RONS.

(A) (B)

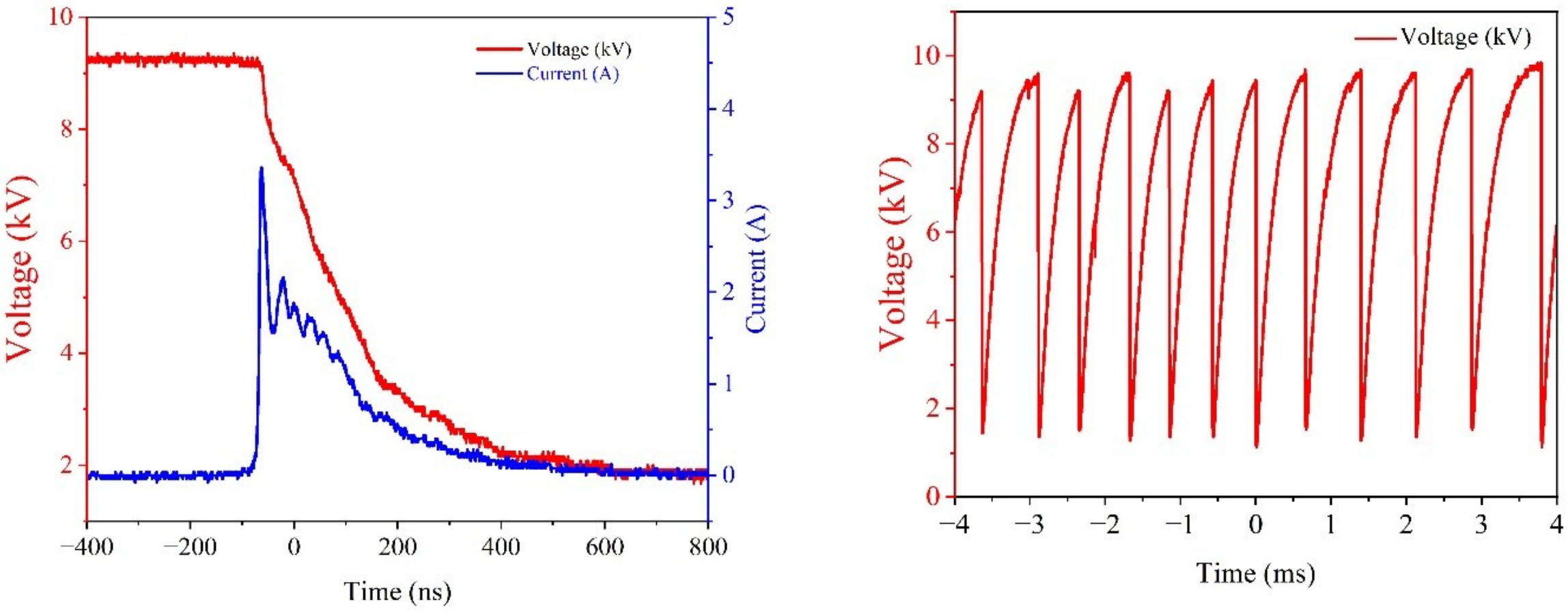

**Figure 3**. Electrical characteristics of the multi-needle TS discharge used for tap water treatment: (A) single-pulse voltage and current waveforms on the microsecond timescale and (B) repetitive applied-voltage waveform showing periodic TS operation.

The multi-needle transient spark (TS) plasma treatment induced modest but systematic changes in the physicochemical properties of tap water compared with the control (Table 1). After plasma exposure at 1 kHz, the pH slightly decreased from 7.90 to 7.70, consistent with the formation of acidic reactive species such as nitric and nitrous acids dissolved from the plasma phase into the liquid. At the same time, total dissolved solids (TDS) and electrical conductivity (EC) increased (from 260.3 to 290.2 ppm and from 460.5 to 515.6 μS/cm, respectively), indicating the generation or release of additional ionic species, likely including RONS and mineral ion solubilization promoted by plasma–liquid interactions. The oxidation–reduction potential (ORP) showed a clear increase (from 184.3 to 197.9 mV), reflecting the enhanced oxidative character of plasma-treated water due to the presence of oxidants such as hydrogen peroxide, ozone-derived species, and reactive radicals. A small rise in temperature (about 1 °C) was also observed, which is typical for transient spark discharges and confirms that the process remains non-thermal. Overall, these results demonstrate that transient spark plasma effectively activates tap water by increasing its oxidative capacity and ionic content while inducing only minor changes in pH and temperature.

**Table 1**. Physicochemical properties of tap water before (control) and after treatment with multi-needle transient spark (TS) plasma at 1 kHz, showing changes in pH, total dissolved solids (TDS), oxidation–reduction potential (ORP), electrical conductivity (EC), and temperature. Values are presented as mean ± standard deviation.

| | pH | TDS (ppm) | ORP (mV) | EC (μS/cm) | temp (°C) |
|---|---|---|---|---|---|
| **Control** | 7.90±0.08 | 260.3± 5.2 | 184.3±6.8 | 460.5±25.4 | 25.2±1.1 |
| **1 kHz TS** | 7.70±0.02 | 290.2±22.9 | 197.9±9.6 | 515.6±30.2 | 26.2±0.5 |

Table 2 summarizes the concentrations of the measured long-lived reactive oxygen and nitrogen species in tap water after treatment with the multi-needle TS discharge at 1 kHz. Hydrogen peroxide was detected at 356 ± 18 μM, whereas ozone was detected at 3.4 ± 1.4 μM. Nitrite and nitrate concentrations were 1105.1 ± 64.8 and 1126.4 ± 113.6 μM, respectively. Because untreated-water RONS concentrations were not measured in this experiment, these values are presented descriptively and no statistical comparison with untreated water is made. In contrast, the concentrations of nitrite ($NO_2^-$, 1105.1 ± 64.8 μM) and nitrate ($NO_3^-$, 1126.4 ± 113.6 μM) were significantly higher, reflecting efficient generation of reactive nitrogen species and their subsequent dissolution and conversion in water. These nitrogen oxyanions are consistent with the slight decrease in pH and the increase in electrical conductivity and total dissolved solids observed after plasma treatment (Table 1), as well as the elevated oxidation–reduction potential. Overall, the results in Table 2 confirm that TS discharge effectively activates tap water by enriching it with chemically stable reactive species that underpin its enhanced oxidative and chemical reactivity.

**Table 2**. Concentrations of RONS detected in tap water after treatment with multi-needle transient spark plasma at 1 kHz (mean ± standard deviation).

| | $H_2O_2$ **(μM)** | $O_3$ **(μM)** | $NO_2^-$ **(μM)** | $NO_3^-$ **(μM)** |
|---|---|---|---|---|
| **1 kHz TS** | 356±18 | 3.4±1.4 | 1105.1±64.8 | 1126.4±113.6 |

## Seedling Emergence and Establishment Dynamics

Significant differences in seedling emergence were observed among treatments (Figure 4). Priming resulted in the highest emergence percentage (~87%), which was significantly greater than the control, while priming+spraying (~79%) showed an intermediate emergence rate. Spraying alone did not differ significantly from the control (Figure 4).

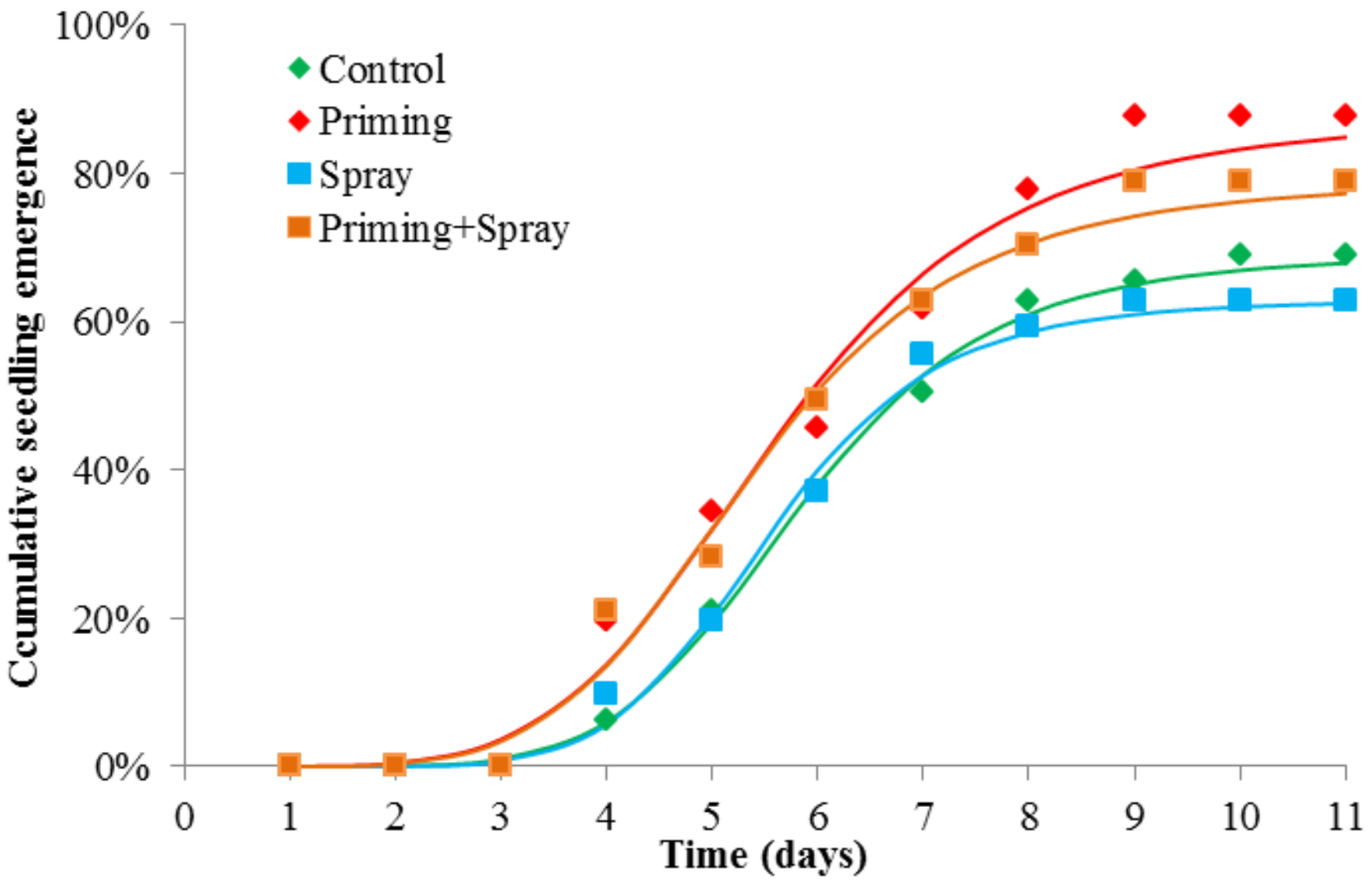

**Figure 4**. Fitting the four-parameter Hill function to cumulative bean seedling emergence percentage data in different PAW treatments.

Time to 50% emergence ($T_{50}$) was significantly reduced in priming (~5.9 days) and priming+spraying (~6.0 days) compared to control and spraying (~6.8 days), indicating faster establishment in primed seeds. Similarly, the area under the emergence curve (AUC), reflecting overall vigor index, was highest in priming (~4.55; $p < 0.05$), followed by priming+spraying (~4.30), while control (~3.50) and spraying (~3.35) showed lower values as shown in Figure 5.

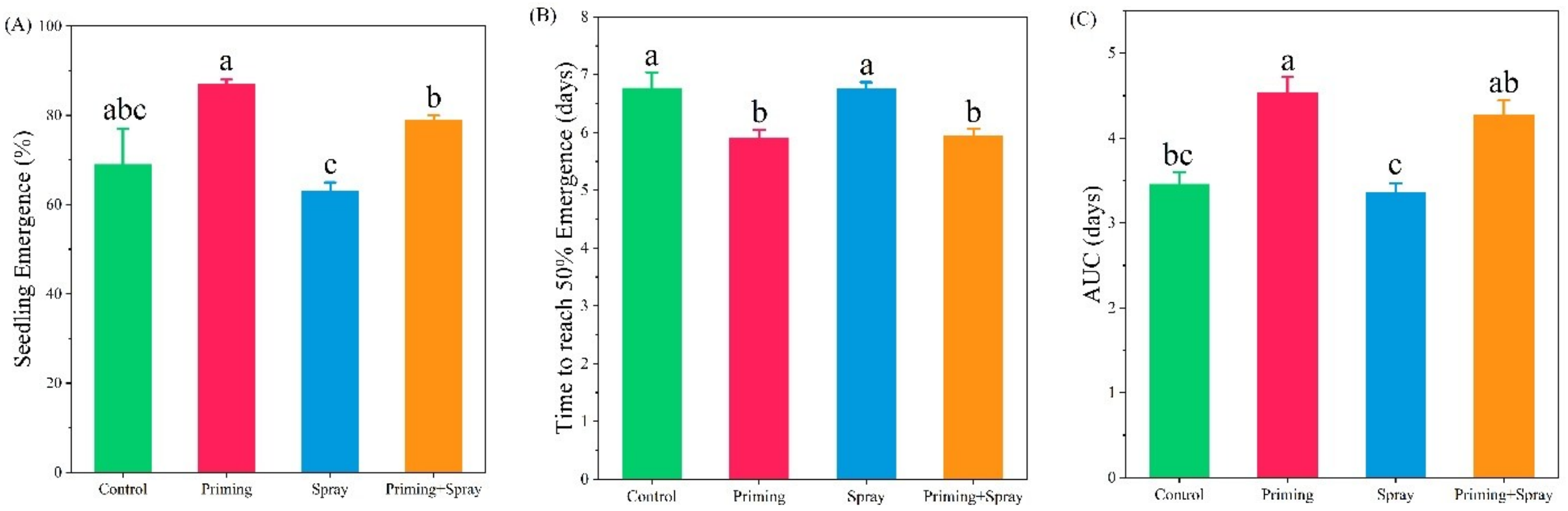

**Figure 5.** Comparison of the mean seedling emergence percentage (A), time to reach 50% emergence (B), and area under the curve (AUC) of bean seeds (C) in different PAW treatments. Means sharing at least one common letter are not significantly different from each other based on the Tukey HSD test at the 0.05 significance level.Error bars represent the standard error (SE) of the mean, n=3.

## Temporal Shoot Elongation Dynamics

Shoot growth differed among treatments (Figure 6). The spraying treatment showed the greatest increase in shoot length over time and the highest final shoot length. Priming also increased final shoot length relative to the control, whereas priming + spraying showed an intermediate response. Priming treatment also significantly increased plant height compared to the control but remained lower than spraying. In contrast, priming+spraying did not differ significantly from either priming or control. The results of linear regression analysis indicated that the rate of shootlength increase was higher in all three treatments compared to the control (Figure 6). Accordingly, for each additional day of the growth period, the increase in shoot length was 0.37± 0.0223, 0.42± 0.0280, 0.57± 0.0378, and 0.42± 0.0199 cm. day in the control, the priming treatment, the spray treatment, and the combined priming and spray treatment, respectively. The highest increase was observed in the spray treatment.

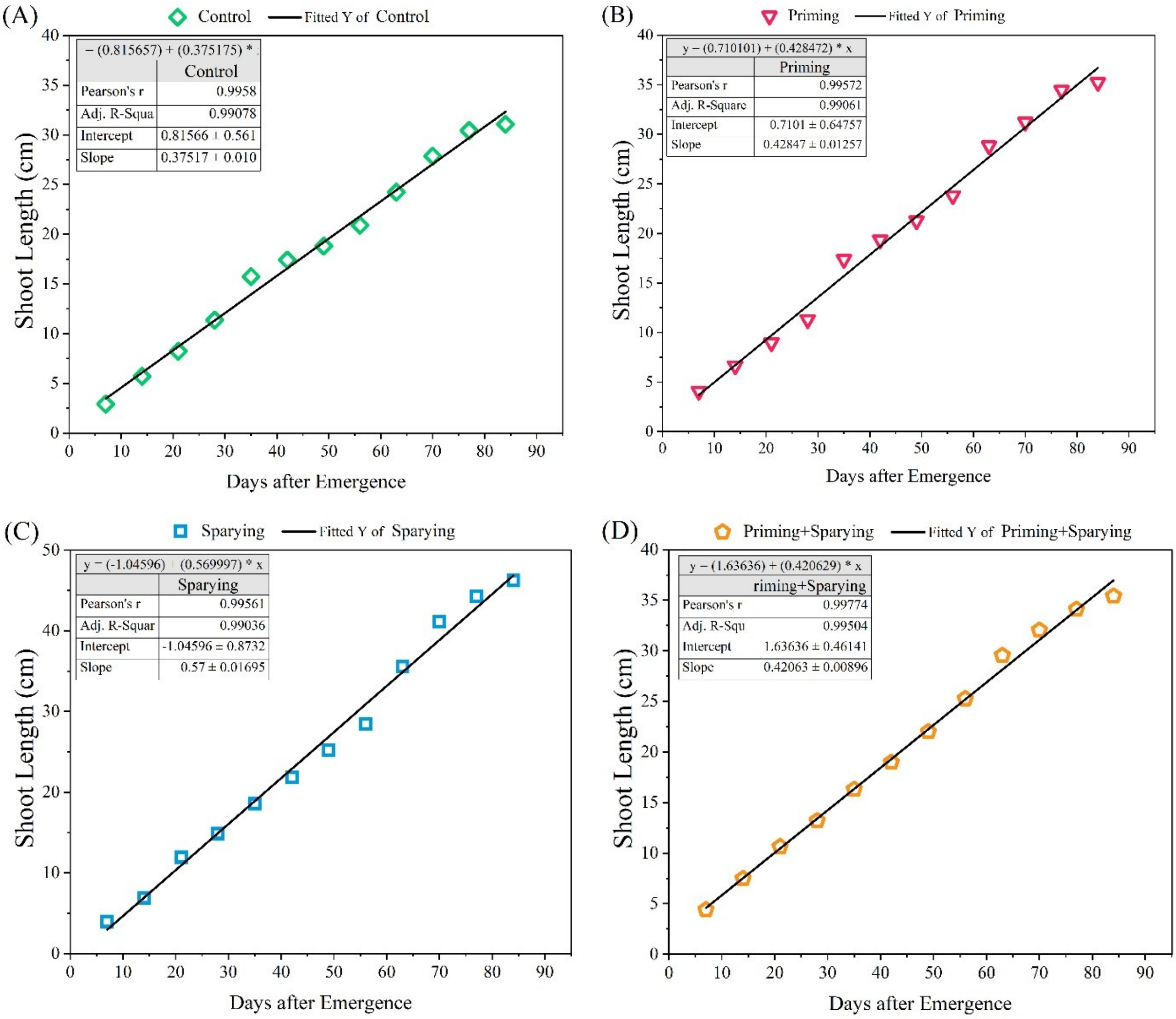

**Figure 6.** Fitting a simple linear regression function to shoot length data over time in different PAW treatments. (A) control, (B) priming, (C) spraying, (D) priming+spraying.

## Final Morphological Growth Traits

Cumulative plant length differed among PAW treatments (Table 3). Spraying produced the highest plant length (65.53 cm), followed by priming (50.40 cm) and priming + spraying (48.56 cm), compared with 42.56 cm in the control. The spraying and priming treatments were significantly higher than the control, whereas the numerical increase observed under priming + spraying was not statistically significant.

## Biomass Accumulation and Dry Matter Allocation

Biomass accumulation varied among treatments (Table 3). Spraying produced the highest mean plant fresh weight (195.7 g) and plant dry weight (36.20 g), both significantly greater than the corresponding control values (122.5 and 23.80 g, respectively; $P < 0.05$). Priming produced a higher numerical plant dry weight (30.47 g) than the control, but this difference was not statistically significant. Priming did not significantly increase plant fresh weight relative to the control. Priming + spraying produced intermediate fresh and dry weights (141.6 and 26.43 g, respectively) that did not differ significantly from the control.

## Biochemical Responses

No significant differences were detected in chlorophyll *a* or total carotenoid content among treatments (Table 4). However, chlorophyll *b* was significantly higher under priming (2.42 mg $g^{-1}$ DM) compared to the control (1.63 mg $g^{-1}$ DM; $p < 0.05$). Spraying and priming + spraying yielded intermediate chlorophyll *b* values (1.80 and 1.94 mg $g^{-1}$ DM, respectively) that did not differ significantly from either priming or the control. Neither protein thiol content nor total protein concentration differed significantly among treatments (Table 4). Although priming yielded the numerically highest values for both protein thiols (31.97 µmol $g^{-1}$ DM) and total proteins (45.16 µg $L^{-1}$), variability among replicates did not produce statistical significance.

Table 3. Comparison of the mean root length (RL), shoot length (SL), RL/SL ratio, plant length (PL), plant fresh weight (PFW), and plant dry weight (PDW) in bean in various PAW treatments.

| | RL (cm) | SL(cm) | RL/SL | PL (cm) | PFW(g) | PDW(g) |
| --- | --- | --- | --- | --- | --- | --- |
| Control | 11.50±0.71b | 31.06±1.44c | 0.37±0.04a | 42.56±O.81c | 122.5±5.08b | 23.80 ±1.15b |
| Priming | 15.17±0.58ab | 35.23±0.28b | 0.43±0.01a | 50.40±0.85b | 150.6±10.96b | 30.47±1.85ab |
| Spraying | 19.33±1.31a | 46.20±1.72a | 0.42±0.02a | 65.53±2.90a | 195.7±12.46a | 36.20±2.71a |
| Priming+ Spraying | 13.17±0.70b | 35.40±1.17b | 0.37±0.02a | 48.56±1.17bc | 141.6±14.40b | 26.43±2.53b |

Means sharing at least one common letter are not significantly different from each other based on the Tukey HSD test at the 0.05 significance level.

Table 4. Comparison of the chlorophyll *a* (ch*a*), chlorophyll *b* (ch*b*), total carotenoids (car), protein thiol (-SH) groups, and proteins in bean in various PAW treatments.

| | **ch*a**** | **ch*b**** | **car*** | **-SH*** | **proteins ($\mu g\ L^{-1}$)** |
|---|---|---|---|---|---|
| Control | 3.62±0.42a | 1.63±0.18b | 0.62±0.07a | 23.98±1.70a | 38.49±2.84a |
| Priming | 4.82±0.30a | 2.42±0.11a | 0.75±0.04a | 31.97±1.16a | 45.16±1.75a |
| Spraying | 3.74±0.15a | 1.80±0.03ab | 0.60±0.05a | 30.78±2.13a | 43.12±4.12a |
| Priming+ Spraying | 3.95±0.29a | 1.94±0.22ab | 0.66±0.05a | 26.81±1.45a | 43.71±0.59a |

* Unit is ($mg\ g^{-1}$ DM).

Means sharing at least one common letter are not significantly different from each other based on the Tukey HSD test at the 0.05 significance level.

## Discussion

This study showed significant differences in seedling emergence kinetics among treatments of PAW as a bio-stimulant agent. The significantly higher emergence percentage and the reduced time to 50% emergence in primed seeds relative to the control are consistent with previous reports that PAW-associated reactive species can promote processes involved in seed hydration and germination (Thirumdas et al. 2018; Arafa et al. 2021; Rathore et al. 2022; Wong et al. 2023; Xie et al. 2025). (Rathore et al. 2022) demonstrated that PAW priming of pea seeds improved germination and enhanced subsequent shoot growth and suggested that changes in seed surface properties and PAW-associated reactive species may contribute to these responses. A comprehensive review (Cai and Sera 2026) reported that seed priming with PAW may accelerate the onset of germination across multiple crop species by modulating the ABA/GA hormonal balance and by enhancing water uptake through RONS-induced changes in membrane permeability. The application of PAW priming has been shown to have potential to substantially increase seed germination in a wide range of crop species. For instance, a synergistic treatment using non-thermal plasma (NTP) and PAW enhanced barley germination (Guragain et al. 2025) while maize seeds treated with dry atmospheric plasma for 20 minutes saw a remarkable increase in their germination rate (Kamseu-Mogo et al. 2025). Similarly, pea seeds soaked in PAW for four minutes exhibited a 75% increase in germination percentage (Gone and Singh 2025) and bell pepper seeds treated with PAW showed a 26% increase in germination percentage (Ferreyra et al. 2025). In our study, the effect of seed priming on emergence was robust, whereas its influence on subsequent vegetative growth was more modest than that of foliar spraying. This difference represents an important finding of the study, as the two application modes produced distinct responses at different stages of plant development. Seed priming was associated primarily with faster and more uniform establishment, whereas repeated foliar application during the vegetative phase produced stronger responses in vegetative growth and biomass accumulation. This distinction may be related to the different timing and route of PAW application, with seed priming occurring during imbibition and germination, whereas foliar spraying was applied to established plants during vegetative development. One possible explanation is that the effects of PAW exposure during priming may be most pronounced during germination and early seedling development. At the same time, repeated foliar application provides additional exposure during subsequent vegetative growth. However, the consumption, persistence, or transformation of RONS after priming was not directly measured during subsequent developmental stages, and this interpretation therefore remains speculative. The pronounced growth promotion was observed under foliar spraying, with plant length, fresh weight, and dry weight exceeding the control by approximately 54%, 60%, and 52%, respectively, which is consistent with the broader PAW literature. (Ndiffo Yemeli et al. 2021) investigated that PAW can provide a source of nitrogen for plant growth in *Arabidopsis*, while also demonstrating that the effects of PAW depend on the balance between its chemical components. In the present outdoor pot system, foliar application may have altered the response because PAW was delivered directly to established foliage rather than through the root environment. However, plant nitrogen status and nutrient uptake were not measured, so the relative contribution of nutritional and signalling effects to the greater biomass accumulation cannot be distinguished from the present data. In our study, the four foliar applications provided repeated exposure of established foliage to PAW throughout the vegetative phase, which may have contributed to the stronger vegetative response observed under foliar treatment. This repeated application may be particularly relevant for determinate bush beans, which have a relatively short vegetative period (Sánchez-Reinoso et al. 2019; Tay et al. 2025).

The stronger vegetative response under foliar application was also reflected in biomass accumulation, with PAW-treated plants producing the highest fresh and dry weights among the treatments. This response is consistent with previous studies reporting increased vegetative growth and biomass following PAW application (Škarpa et al. 2020; Rashid et al. 2021b; Priatama et al. 2023). (Kizer et al. 2025) further demonstrated that PAW can influence plant growth through the combined effects of nitrogen-containing and reactive species, with responses differing between roots and shoots. In the present outdoor pot system, foliar application delivered PAW directly to the leaf surface of established plants, potentially producing a response that differed from seed priming because of the different timing and site of exposure. It might have bypassed root–shoot signalling entirely, delivering RONS directly to photosynthetically active tissue. The stronger response observed under foliar application also highlights the potential importance of application route, as responses to PAW may differ between foliar and root-directed applications (Adhikari et al. 2019; Rodrigues de Queiroz et al. 2023; Tsuboyama et al. 2024). Similarly, (Ferreyra et al. 2025) reported that PAW irrigation promoted biomass production in tomato and bell pepper without significant changes in chlorophyll content, indicating that growth responses are not necessarily accompanied by changes in pigment concentration. The observation that foliar application enhanced biomass without significantly altering pigment concentrations in our study is consistent with previous reports of PAW-associated growth responses without corresponding changes in photosynthetic pigments (De Saeger et al. 2020; Atero-Calvo et al. 2025; Dey et al. 2025). The observed increase in biomass may therefore involve processes other than detectable changes in pigment concentration. A contribution from PAW-derived nitrogen and changes in cell expansion are possible explanations (Goñi et al. 2021; Shaukat et al. 2021).

Despite the marked increase in biomass under foliar spraying, the root-to-shoot allocation pattern remained unchanged relative to the control. This indicates that the increase in biomass was not accompanied by a detectable shift in biomass allocation between roots and shoots under the conditions tested. Previous studies have shown that PAW can promote growth without necessarily causing substantial oxidative damage, although the response depends on plant species, PAW composition, and treatment conditions (Adhikari et al. 2019; Kostoláni et al. 2021; Tsuboyama et al. 2024; Veerana et al. 2024). In the present study, the unchanged root-to-shoot allocation and protein thiol levels indicate that no detectable alteration in these measured parameters accompanied the increase in biomass. The stability of protein thiol (–SH) groups indicates that no detectable alteration of the measured protein thiol pool occurred under the applied treatment conditions, as thiol depletion would be expected under conditions of oxidative distress that often accompany shifts in dry matter allocation (Ostaszewska-Bugajska et al. 2015; Ameztoy et al. 2019; Gámez-Arcas et al. 2022). This finding could be a valuable option for agronomic applications, as maintaining a stable root-shoot ratio is desirable for resource acquisition, lodging resistance, and post-harvest standability (Ding et al. 2025; Kizer et al. 2025; Wan et al. 2025).

A particularly noteworthy finding in our study is the selective increase in chlorophyll *b* concentration under priming, without simultaneous changes in chlorophyll *a* or total carotenoids. Changes in chlorophyll composition, particularly a relative increase in chlorophyll *b*, can occur as part of adjustments of the photosynthetic antenna system to differences in light environment (Evans 1988; Kitajima and Hogan 2003; Murchie and Niyogi 2011). However, light availability within the canopy, chlorophyll *a/b* ratio, chlorophyll fluorescence, gas exchange, and other indicators of photosynthetic performance were not measured in the present study. Therefore, the increase in chlorophyll *b* may indicate an adjustment of pigment composition, but its physiological significance and any relationship with canopy light conditions cannot be established from the present data. Chlorophyll *b* constitutes approximately half the chlorophyll in peripheral light-harvesting complexes (LHC) and is absent from photosynthetic reaction centres (Kume et al. 2018; Janik-Zabrotowicz and Gruszecki 2023; Saga et al. 2025). An increase in chlorophyll *b* relative to chlorophyll *a* is commonly associated with shade acclimation and expansion of the LHCII antenna, which can enhance photon capture under reduced irradiance (Zhao et al. 2017; Zeliou et al. 2022; Gjindali and Johnson 2023). For example, a study on Bermudagrass (*Cynodon dactylon*), mild shade specifically enriched chlorophyll *b* and upregulated LHCB2 transcripts, while more severe shade instead triggered accumulation of chlorophyll *a* and carotenoids (Wang et al. 2024). The compact, self-supporting canopy of determinate bush beans creates substantial mutual shading among leaves, particularly at the lower nodes (Stoochnoff et al. 2022). The observed chlorophyll *b* response could therefore be consistent with a shade-acclimation-related adjustment of the light-harvesting system. This interpretation remains a hypothesis, however, and the chlorophyll *b* response alone should not be taken as direct evidence of LHCII assembly or shade acclimation.

The absence of significant changes in protein thiols and total soluble proteins indicates that the treatments did not produce detectable changes in these measured biochemical parameters. Protein thiols are important components of cellular redox regulation and can undergo reversible oxidation in response to reactive oxygen species; however, the measurement of total protein thiols alone does not provide a complete assessment of cellular redox status or oxidative stress (Zagorchev et al. 2013; Nietzel et al. 2019). Protein thiols can therefore provide useful information on treatment-related changes in protein redox status, but their stability in the present study should not be interpreted as evidence that oxidative processes were absent. The absence of significant changes in protein thiol (–SH) groups and total protein concentrations nevertheless provides information about the biochemical response to the applied PAW treatments. Protein thiols are important targets of oxidative modification, and changes in their abundance or redox state can occur in response to reactive species (Viner et al. 1999; Kramárová et al. 2012; Adhikari et al. 2019). The unchanged thiol levels observed here indicate that no detectable alteration of the measured protein thiol pool occurred under the applied treatment conditions. This result is consistent with the findings of what (Kostoláni et al. 2021) observed in pea seedlings treated with PAW, where growth was enhanced without detectable oxidative damage. However, it's worth noting that the same study found barley seedlings showed DNA damage and reduced growth under PAW treatment, underscoring just how species-dependent these responses can be. Similarly, (Kalisz et al. 2025) reported that PAW treatment of oregano affected oxidative and antioxidant parameters, including $H_2O_2$ and glutathione, demonstrating that biochemical responses can vary with plant species and treatment conditions. The concept of a hormetic dose-response, whereby relatively low levels of reactive species may stimulate physiological processes whereas higher exposure can become inhibitory, has been proposed in the PAW literature (Zambon et al. 2020; Schirrmacher 2021; Romanjek Fajdetić et al. 2024). The positive growth responses observed in the present study, together with the absence of detectable changes in protein thiols and total soluble proteins, are compatible with a treatment that did not cause measurable alteration of these biochemical parameters. However, the present experiment did not evaluate a range of RONS concentrations or exposure intensities and therefore cannot establish a hormetic response or define a beneficial RONS window. More comprehensive assessment of oxidative and redox responses, including hydrogen peroxide, glutathione status, antioxidant enzyme activities, and time-resolved redox measurements, would be required to determine how the applied PAW treatments affected plant redox homeostasis.

The absence of an additional benefit from the combined priming + spraying treatment is an important finding. Although seed priming improved early establishment and foliar spraying produced stronger effects on vegetative growth, their combination did not result in a further increase in growth under the conditions tested (Kissoudis et al. 2014; Antoniou et al. 2016; Fedoreyeva 2024). Instead, the combined treatment produced intermediate results that did not significantly exceed those of either single application for most parameters. A similar pattern was reported by (Rashid et al. 2021a) in rice, where combined plasma seed treatment and foliar PAW application did not always surpass single treatments. The response to combined treatments may, however, depend on the intensity, timing, and nature of the signals applied. For example, (Gul et al. 2026) reported that an appropriately selected intermediate dose of salicylic acid combined with PAW produced synergistic improvements in tomato germination and seedling growth, accompanied by changes in antioxidant and hormone-related responses. These findings indicate that combined treatments may produce additive, synergistic, or non-additive effects depending on the treatment conditions and signalling context. In the present study, the absence of an additional response should therefore not be interpreted as evidence of an intrinsic limitation of sequential PAW exposure. Saturation or transient desensitisation of redox signalling could contribute to the observed response, but these mechanisms were not directly tested. Systematic variation of PAW dose, RONS concentration, application frequency, and the interval between priming and foliar application will be required to determine the conditions under which combined PAW treatments produce additive or synergistic effects (Kärkönen and Kuchitsu 2015; Hasanuzzaman et al. 2020; Hendrix et al. 2025). This hypothesis warrants further investigation through time-resolved measurements of antioxidant enzyme activity.

An additional consideration is the potential contribution of PAW-derived nitrogen to plant growth. The PAW used in this study contained approximately 1.126 mM nitrate ($NO_3^-$) and 1.105 mM nitrite ($NO_2^-$). Consequently, repeated foliar application may have supplied a small additional source of nitrogen-containing species to the plants. However, the actual plant-available nitrogen dose and subsequent nitrogen uptake were not quantified in the present study. Therefore, the contribution of PAW-derived nitrate and nitrite to the observed biomass accumulation cannot be excluded, and the growth responses should not be attributed exclusively to RONS-mediated mechanisms. Further experiments including nitrogen-matched controls and measurements of plant nitrogen uptake would be required to distinguish the nutritional contribution of PAW-derived nitrogen from other effects associated with PAW treatment.

The results of this study may provide practical implications for PAW deployment in bean production systems. For determinate bush beans grown in mechanised, temperate agriculture, foliar spraying during the vegetative phase could be a practical application mode. The relatively compact canopy and short growth window of Type I beans may facilitate scheduled spray applications that can be incorporated into existing pest and nutrient management programmes without requiring additional infrastructure. Seed priming remains a useful complementary strategy when rapid and uniform stand establishment is a priority, for example in late sowings or under suboptimal soil temperatures, as indicated by the reduced time to emergence observed following priming in this study. For indeterminate climbing beans, which generally have a prolonged vegetative phase and a more open, vertically trained canopy, the relative responses to priming and spraying may differ. In our recent study on a climbing bean variety, priming alone produced marked effects on vegetative growth (Ghulam et al. 2026) in contrast to the stronger biomass response to foliar application observed here. Although these findings come from separate experiments and should not be interpreted as direct evidence that canopy architecture determines PAW efficacy, the contrasting responses suggest that genotype, growth habit, developmental duration, and production conditions may all be relevant when selecting a PAW application strategy. Further comparative studies using common genotypes and standardised application conditions would help to determine the extent to which these factors influence PAW responses in bean production.

## Conclusion

This study demonstrates that the response of determinate bush bean (*Phaseolus vulgaris* L., Type I) to PAW differed according to the application method. Under the outdoor pot conditions examined, seed priming primarily affected early plant establishment, as shown by faster emergence and improved emergence performance, whereas repeated foliar application during the vegetative phase produced stronger responses in plant height and biomass accumulation. The combined priming and foliar treatment did not provide additional growth benefits compared with foliar application alone, indicating that the responses to the two application methods were not additive under the conditions tested. The absence of significant changes in protein thiol groups and total soluble proteins indicates that the treatments did not produce detectable changes in these biochemical parameters, although the involvement of redox signalling or other physiological mechanisms cannot be excluded. Similarly, the increase in chlorophyll *b* following priming may be consistent with an adjustment of the light-harvesting system, but this interpretation remains a hypothesis rather than direct evidence of shade acclimation or LHCII remodelling.

The contrasting responses observed here and in our previous study on a climbing bean variety suggest that PAW responses may vary among genotypes and growth habits; however, this comparison was not performed within a single side-by-side experiment but two independent experiments in two successive seasons. Further studies involving multiple bean genotypes and growth habits, replicated field experiments, and direct measurements of canopy light environment, nitrogen status, in-depth photosynthetic performance, and antioxidant responses are required to determine the physiological basis, consistency, and agronomic relevance of the different responses to PAW application methods. Such validation will be important for developing evidence-based PAW application strategies for bean production.

## Declarations

**Competing interests:** The authors declare no competing interests.

**Author contributions:** BŠ and MG presented initial idea; BŠ, ZM, and FGF did the conceptualization; MG and FGF collected data and performed the statistical analysis; RM prepared PAW for experiments, MG, RM, and FGF wrote the first draft of the manuscript; ZM bearer of finance; ZM and BŠ reviewed and edited the final version of the manuscript. All authors revised the final version.

**Data availability**: The dataset of this article will be made available by the authors upon request.

## Acknowledgments

This work was funded by the EU NextGenerationEU through the Recovery and Resilience Plan for Slovakia under the projects No. 09I03-03-V02-00036 and No. 09I03-03-V03-00033 EnvAdwice.